\documentclass[%
 aps,prb,reprint,
 amsmath,amssymb,
 superscriptaddress,
 longbibliography,
]{revtex4-2}

\usepackage[T1]{fontenc}
\usepackage{bm}
\usepackage{amsthm}
\usepackage[colorlinks=true,linkcolor=blue,citecolor=blue,urlcolor=blue]{hyperref}

\newcommand{\up}{\uparrow}
\newcommand{\dn}{\downarrow}
\newcommand{\Gset}{\mathcal G_{\Lambda}}
\newcommand{\Fock}{\mathcal F}
\newcommand{\LL}{\mathcal L}
\newcommand{\Wmap}{\mathcal W}
\newcommand{\Sc}{\mathcal S}
\newcommand{\norm}[1]{\lVert #1\rVert}
\newcommand{\av}[2]{\langle #1\rangle_{#2}}
\newcommand{\ip}[2]{\langle #1,#2\rangle}
\newcommand{\Var}{\operatorname{Var}}
\newcommand{\Tr}{\operatorname{Tr}}
\newcommand{\eps}{\varepsilon}
\newcommand{\ii}{\mathrm{i}}

\newcommand{\Nhat}{\widehat N}
\newcommand{\lmax}{\lambda_{\max}}
\newcommand{\Jb}{\bm J}

\newtheorem{theorem}{Theorem}

\begin{document}

\title{Absence of superconductivity in the half-filled $t$-$J$-$U$ model}

\author{Benedikt Fauseweh}
\email{benedikt.fauseweh@tu-dortmund.de}
\affiliation{Department of Physics, TU Dortmund University, 44227 Dortmund, Germany}

\date{\today}

\begin{abstract}
We prove that the ground states of the $t$-$J$-$U$ model, the Hubbard model with on-site repulsion $U>0$ and an additional antiferromagnetic exchange $J\ge0$ between neighboring sites,  at half filling do not exhibit superconducting off-diagonal long-range order. For every connected bipartite graph with maximum degree at most $\Delta$ and for $J\Delta\le4U$, the largest eigenvalue of the two-particle reduced density matrix is $o(V)$ in the number of sites $V$. On the square lattice this excludes the $d$-wave gossamer superconductivity that various theoretical calculations have predicted for the half-filled model, including its coexistence with antiferromagnetism. The proof extends our recent result for the Hubbard model, and we focus on the required changes in the proof technique. The results of this paper have been formally verified in the Lean theorem prover.
\end{abstract}

\maketitle

\textit{Introduction.}---The $t$-$J$-$U$ model is the Hubbard model~\cite{Hubbard1963} with an additional antiferromagnetic exchange interaction $J$ between electrons on neighboring sites~\cite{Daul2000,Basu2001,Zhang2003}. It differs from the $t$-$J$ model~\cite{ZhangRice1988}, to which it reduces in the limit $U\to\infty$, in that doubly occupied sites are not excluded but cost the energy $U$. With $J$ and $U$ as independent parameters, it has been used as an effective model of the cuprate superconductors for values of $U$ on the order of the bandwidth~\cite{Gan2005,Abram2013,Spalek2017, Spalek2022, Fidrysiak2023}. 

Laughlin~\cite{Laughlin2006} introduced the notion of a gossamer superconductor, a superconducting state with a small superfluid density that is described by a BCS wave function with a partial Gutzwiller projection and that, unlike the fully projected state, remains superconducting at half filling. References \cite{Zhang2003,Gan2005} studied this wave function for the $t$-$J$-$U$ model on the square lattice in the Gutzwiller approximation. They found that the half-filled system is a $d$-wave gossamer superconductor if $U$ is smaller than a critical value $U_c$ of the order of the bandwidth, and a Mott insulator if $U>U_c$. In their calculations antiferromagnetic order was not considered. Gutzwiller renormalized calculations also yield a $d$-wave superconducting ground state at half filling for moderate $U$, either without antiferromagnetic order or in coexistence with it~\cite{Yuan2005,Abram2013,Abram2014}. A half-filled gossamer superconductor was also obtained for anisotropic hopping~\cite{Feng2024}. On the other hand, no superconductivity was found at half filling in a calculation with $J=4t^2/U$~\cite{Heiselberg2009}.

Superconductivity was observed in twisted bilayer WSe$_2$ near half filling~\cite{Xia2025} and, at half filling, adjacent to a Mott transition~\cite{Xia2026}. In triangular-lattice extensions of the $t$-$J$-$U$ model, Ref.~\cite{Zegrodnik2026} found optimal pairing when a van Hove singularity occurs at half filling. Reference \cite{Jin2026} proposed a $d+id$ gossamer superconductor at half filling and zero displacement field.

All previous theoretical studies rely on approximations, and to our knowledge it has not been decided whether the exact ground state of the half-filled $t$-$J$-$U$ model can be superconducting.

For the Hubbard model, $J=0$, this question was answered in a recent paper~\cite{FausewehI}, hereafter referred to as I. There we proved that, for every $U>0$, the ground states of the half-filled Hubbard model on an arbitrary connected bipartite graph of bounded degree do not exhibit superconducting off-diagonal long-range order (ODLRO)~\cite{Yang1962}. The proof is based on the spin-reflection positivity of Lieb~\cite{Lieb1989}, which is applied to states of low energy, and it requires no information on the charge gap \cite{Tasaki2021}. This is essential for the present problem, as the gossamer superconductor has been proposed for the metallic side of the Mott transition, where no gap is expected.

In this paper we extend the result of I to the $t$-$J$-$U$ model. We prove that the largest eigenvalue of the two-particle reduced density matrix of every half-filled ground state is $o(V)$ in the number of sites $V$, provided that $U>0$, $J\ge0$, and $J\Delta\le4U$, where $\Delta$ is the maximum degree of the graph. On the square lattice, 
for $J=t/3$ it is satisfied for all $U\ge t/3$, and thus in almost the entire range in which a superconducting ground state has been predicted. The proof follows that of I, and we describe only the differences in the steps. That mainly concerns the representation of the exchange interaction in the spin-reflection argument, which is the origin of the condition $J\Delta\le4U$, and the estimate of certain matrix overlaps at low energy, which in I were based on the on-site repulsion and are here based on the exchange interaction. 

We also show that the inequality underlying the spin-reflection argument is violated for $J\Delta>4U$ on regular graphs. The complete proof, including the parts that are identical to I, has been formalized and machine-checked in the Lean~4 proof assistant~\cite{Lean4,Mathlib,ZenodoTJU}.

\textit{Model and main result.}---Let $\Lambda$ be a finite connected bipartite graph with $V$ vertices and maximum degree at most $\Delta$. We write $i\sim j$ if the vertices $i$ and $j$ are adjacent, and we denote by $z_i\le\Delta$ the degree of the vertex $i$ and by $d(i,j)$ the graph distance between the vertices $i$ and $j$. Let $c_{i\sigma}$ be the annihilation operator of an electron with spin $\sigma\in\{\up,\dn\}$ at the vertex $i$, and let $n_{i\sigma}=c_{i\sigma}^\dagger c_{i\sigma}$, $n_i=n_{i\up}+n_{i\dn}$, and $\Nhat=\sum_in_i$ be the number operators and $\bm S_i=\tfrac12\sum_{\sigma,\sigma'}c_{i\sigma}^\dagger\bm\sigma_{\sigma\sigma'}c_{i\sigma'}$ the spin operators, where $\bm\sigma$ is the vector of Pauli matrices. We consider the Hamiltonian
\begin{align}
 H={}&-\sum_{i\sim j}\sum_{\sigma}c_{i\sigma}^\dagger c_{j\sigma}
   +U\sum_{i}n_{i\up}n_{i\dn}\notag\\
 &+\frac J2\sum_{i\sim j}\bm S_i\cdot\bm S_j ,
 \label{eq:H}
\end{align}
where the hopping amplitude $t$ is taken as the unit of energy. The exchange energy of each edge of the graph is thus $J\bm S_i\cdot\bm S_j$. On the square lattice, Eq.~\eqref{eq:H} is the Hamiltonian of Refs.~\cite{Zhang2003,Gan2005,Yuan2005,Heiselberg2009,Abram2013}. The term $-\tfrac14Jn_in_j$, which accompanies the exchange in the $t$-$J$ model obtained from the Hubbard model at strong coupling~\cite{Daul2000,Abram2014} and in the $t$-$J$-$U$ model of Ref.~\cite{Basu2001}, is not considered. We denote by $\Gset$ the set of all normalized ground states of $H$ in the sector $\Nhat=V$, that is, at half filling.

As in I, the two-particle reduced density matrix of a state $\psi$ is defined by
\begin{equation}
 \rho_2(\psi)_{\alpha\beta,\gamma\delta}
 =\langle\psi|c_\alpha^\dagger c_\beta^\dagger c_\delta c_\gamma|\psi\rangle ,
 \label{eq:rho2}
\end{equation}
where $\alpha,\beta,\gamma,\delta\in\Lambda\times\{\up,\dn\}$ denote spin orbitals. Its largest eigenvalue is
\begin{equation}
 \lmax\bigl(\rho_2(\psi)\bigr)=\max_{\norm h=1}\norm{B_h\psi}^2,\quad
 B_h=\sum_{\alpha,\beta}h_{\alpha\beta}c_\beta c_\alpha ,
 \label{eq:rayleigh}
\end{equation}
with $\norm h^2=\sum_{\alpha,\beta}|h_{\alpha\beta}|^2$. States $\psi$ on a sequence of graphs exhibit superconducting ODLRO if $\lmax(\rho_2(\psi))\ge\rho V$ with a constant $\rho>0$ that is independent of $V$~\cite{Yang1962}. Our main result is the following.

\begin{theorem}\label{thm:main}
Let $\Delta\in\mathbb N$, and let $U>0$ and $J\ge0$ satisfy $J\Delta\le4U$. For every $\eps>0$ there exists $V_0=V_0(\eps,U,J,\Delta)$ such that
\begin{equation}
 \lmax\bigl(\rho_2(\psi)\bigr)<\eps V
 \label{eq:main}
\end{equation}
for every connected bipartite graph $\Lambda$ with maximum degree at most $\Delta$ and $V\ge V_0$ vertices, and for every $\psi\in\Gset$.
\end{theorem}

Equivalently, along every sequence of such graphs with $V\to\infty$,
\begin{equation}
 \lim_{V\to\infty}\,\sup_{\psi\in\Gset}\frac{\lmax\bigl(\rho_2(\psi)\bigr)}V=0 .
 \label{eq:limit}
\end{equation}
The condition translates to $U\ge J$ on the square lattice, $U\ge\tfrac34J$ on the honeycomb lattice, and $U\ge\tfrac12dJ$ on the hypercubic lattice in $d$ dimensions. As in I, the bound is uniform in the graph and in the ground state, the pair orbital $h$ in Eq.~\eqref{eq:rayleigh} is arbitrary, and neither translation invariance nor sublattices of equal size are required.

As an example, let $w_{ij}$ be complex numbers with $|w_{ij}|\le1$, defined for all ordered pairs of adjacent vertices, and let
\begin{equation}
 \mathcal P_w=\sum_{i\sim j}w_{ij}\,c_{j\dn}c_{i\up} .
 \label{eq:bondpair}
\end{equation}
Since $\mathcal P_w=B_h$ with $\norm h^2\le\Delta V$, Eq.~\eqref{eq:rayleigh} and Theorem~\ref{thm:main} give
\begin{equation}
 \frac1{V^2}\langle\psi|\mathcal P_w^\dagger\mathcal P_w|\psi\rangle
 \le\frac{\Delta\,\lmax\bigl(\rho_2(\psi)\bigr)}V<\Delta\eps
 \label{eq:bond}
\end{equation}
for $V\ge V_0$ and $\psi\in\Gset$. If $w_{ij}=w_{ji}$, then $\mathcal P_w$ is the sum of the singlet pair operators $w_{ij}(c_{j\dn}c_{i\up}-c_{j\up}c_{i\dn})$ over the edges of the graph. On the square lattice, the choice $w_{ij}=1$ on horizontal and $w_{ij}=-1$ on vertical bonds defines the $d_{x^2-y^2}$ pair operator $\mathcal P_d$, and the left-hand side of Eq.~\eqref{eq:bond} is the corresponding pair correlation function, averaged over all pairs of bonds.

\textit{Proof of Theorem~\ref{thm:main}.}---For $J=0$ the statement is Theorem~1 of I, and we assume $J>0$ in what follows. The proof follows that of I. We first recall its structure and then go through the statements of I that depend on the Hamiltonian and describe how each of them is modified. We use the notation of I. In particular $G=H-\tfrac U2\Nhat$, $E$ is the lowest eigenvalue of $G$ on the Fock space $\Fock$, and $\Gamma(\xi)=\langle\xi|(G-E)|\xi\rangle\ge0$ is the excess energy of a unit vector $\xi\in\Fock$.

The proof in I is by contradiction and rests on three lemmas. Lemma~1 of I states that $G\psi=E\psi$ for every $\psi\in\Gset$, that is, the minimum of $G$ over all particle numbers is attained at half filling. If the theorem does not hold, there are $\rho>0$ and arbitrarily large graphs with a ground state $\psi\in\Gset$ such that $\lmax(\rho_2(\psi))\ge\rho V$.

We show in I that for at least one of the four spin channels $(\sigma,\tau)$ the amplitudes $A_{ij}=\langle\phi|c_{j\tau}c_{i\sigma}|\psi\rangle$ satisfy $\sum_{i,j}|A_{ij}|^2\ge\rho V/4$. For this channel we define
\begin{equation}
 P_i=\sum_{j\in\Lambda}\overline{A_{ij}}\,c_{j\tau}c_{i\sigma},
 \qquad F=\frac1V\sum_{i\in\Lambda}P_i .
 \label{eq:pair}
\end{equation}
We then introduce a new wave function $\chi=(\psi+F\psi)/\norm{\psi+F\psi}$, and show that it has an excess energy that is controlled by $V$, i.e., $\Gamma(\chi)\le C_{\Delta,U}/\sqrt V$.

We order the vertices cyclically with consecutive vertices at distance at most three (Appendix~D of I). A segment $I$ of $m$ consecutive vertices thus has diameter at most $3(m-1)$. For a unit vector $\xi\in\Fock$ we define
\begin{equation}
 r_I(\xi)=\frac1m\sum_{i\in I}\operatorname{Re}\av{P_i}\xi ,
 \quad \av{P_i}\xi=\langle\xi|P_i|\xi\rangle .
 \label{eq:segment}
\end{equation}
Averaging $r_I(\chi)$ over the $V$ starting vertices counts each $i$ exactly $m$ times. The mean is therefore $\operatorname{Re}\av F\chi=\norm{F\psi}^2/(1+\norm{F\psi}^2)$, since $F$ lowers the particle number by two. Thus for each $m\le V$ some segment satisfies $r_I(\chi)\ge\rho^2/32$.

Lemma~2 of I shows that sufficiently strong pairing implies strong spin fluctuations. Specifically it states that for every pairing $a>0$ there is a $b>0$ such that
\begin{equation}
 r_I(\xi)\ge a\quad\Longrightarrow\quad\max_{\ell}\Var_\xi\bigl(J_I^\ell\bigr)\ge b.
 \label{eq:spinlemma}
\end{equation}
This applies for all segments $I$ of length $m$ and all unit vectors $\xi$ with sufficiently low excess energy $\Gamma(\xi)\le\eps_m$ on graphs with $V\ge V_m$, where $\eps_m>0$ and $V_m$ depend on $m$. Importantly the bound $b$ does not depend on $m$. Here $J_I^\ell$, $\ell\in\{x,y,z\}$, are the components of the staggered spin $\Jb_I=m^{-1}\sum_{i\in I}\eta_i\bm S_i$ of the segment (not to be confused with the exchange constant $J$), and $\eta_i=1$ on one sublattice and $\eta_i=-1$ on the other. Lemma~3 of I constructs a functional of states that includes both pairing and the spin expectation value squared. If $\Var_\xi(J_I^\ell)\ge b$ for some $\ell$, one of two conditional states $\xi_\star$ obtained from $\xi$ satisfies
\begin{align}
 \Sc_I(\xi_\star)&\ge\Sc_I(\xi)+\tfrac14ab^2-7e_m,\notag\\
 \Gamma(\xi_\star)&\le4\bigl(\Gamma(\xi)+e_m\bigr),
 \label{eq:increase}
\end{align}
where $\Sc_I(\xi)=r_I(\xi)+a|\av{\Jb_I}\xi|^2$ and $e_m=8(1+\Delta)/m$. Since $\Sc_I$ is bounded, a comparison of its suprema at two segment lengths gives a contradiction.

The explicit form of the Hamiltonian is relevant in three ways. First, in norms of double commutators with $G$. Second, through the spin-reflection positivity on which Lemmas~1 and 2 of I are based. Third, through the symmetries of $G$. The statements of I that do not involve the Hamiltonian, such as the properties of $\rho_2$ and of the segments (Appendixes~A and D of I), hold without change.

Double commutators with $G$ occur in two places. Lemma~C1 of I bounds $\norm{[F^\dagger,[G,F]]}$ and yields the estimate of $\Gamma(\chi)$. The exchange terms are estimated in the same way as the on-site terms, and Lemma~C1 of I holds with $C_{\Delta,U}=80U+32\Delta$ replaced by $C_{\Delta,U, J} = 80U+32\Delta+64J\Delta$. Lemma~H2 of I bounds $\norm{[J_I^\ell,[J_I^\ell,G]]}$ and determines $e_m$. In I only the hopping terms contributed, because $J_I^\ell$ commutes with the on-site interaction. Here the exchange terms contribute as well, and we obtain $\norm{[J_I^\ell,[J_I^\ell,G]]}\le(16+8J)\Delta/m$. Consequently, Lemma~3 of I holds with $e_m=(1+16\Delta+8J\Delta)/(16m)$ in Eq.~\eqref{eq:increase}.

Lemma~1 of I and the first part of the proof of Lemma~2 of I are based on a representation of the vectors $\xi\in\Fock$ by matrices $C$, whose rows and columns are labeled by the configurations of the up electrons and of the down holes. These configurations are described by spinless fermions on $\Lambda$ with annihilation operators $a_i$ and occupation numbers $N_i=a_i^\dagger a_i$ (Lemma~B1 of I). The representation does not depend on the Hamiltonian. For $J=0$ the operator $G-E$ is represented by the map $\LL(C)=TC+CT-U\sum_iN_iCN_i$ with a Hermitian matrix $T$ [Eq.~(23) of I], and the method rests on the inequality $\ip M{\LL(M')}\le0$ for positive semidefinite matrices $M$ and $M'$ with $MM'=0$ (Lemma~B2 of I), where $\ip CM=\Tr C^\dagger M$.

For $J>0$ the map $\LL$ has to be determined anew. We write $q_i=n_i-1$ and $S_i^\pm=S_i^x\pm\ii S_i^y$ and use the identity
\begin{align}
 2\bm S_i\cdot\bm S_j={}&\sum_\sigma\bigl(n_{i\sigma}-\tfrac12\bigr)\bigl(n_{j\sigma}-\tfrac12\bigr)
 +S_i^+S_j^-+S_i^-S_j^+\notag\\
 &-\tfrac12q_iq_j .
 \label{eq:split}
\end{align}
The first term on the right-hand side does not couple the two spin directions and contributes only to the matrix $T$. The operator $S_i^+S_j^-$ is represented by $C\mapsto-E_{ij}CE_{ij}^\dagger$ with $E_{ij}=a_i^\dagger a_j$. In the last term we write $-q_iq_j=\tfrac12(q_i-q_j)^2-\tfrac12(q_i^2+q_j^2)$ and combine it with the on-site repulsion, which in $G$ takes the form $\tfrac U2\sum_i(q_i^2-1)$. Since $q_i$ is represented by $C\mapsto N_iC-CN_i$, we obtain
\begin{align}
 \LL(C)={}&T_JC+CT_J-\sum_i\Bigl(U-\frac{Jz_i}4\Bigr)N_iCN_i\notag\\
 &-\frac J8\sum_{i\sim j}(N_i-N_j)C(N_i-N_j)\notag\\
 &-\frac J2\sum_{i\sim j}E_{ij}CE_{ij}^\dagger
 \label{eq:L}
\end{align}
with a Hermitian matrix $T_J$. Equation~\eqref{eq:L} replaces Eq.~(23) of I, to which it reduces for $J=0$.

If $J\Delta\le4U$, all coefficients in Eq.~\eqref{eq:L} are nonnegative, and the proof of Lemma~B2 of I applies to each of its terms. Hence
\begin{equation}
 \ip{M}{\LL(M')}\le0
 \label{eq:reflect}
\end{equation}
for all positive semidefinite matrices $M$ and $M'$ with $MM'=0$. Equation~\eqref{eq:reflect} replaces Lemma~B2 of I, and the condition $J\Delta\le4U$ enters the proof only through this inequality. As in I, the map $\LL$ is self-adjoint with respect to the inner product $\ip\cdot\cdot$ and satisfies $\LL(C^\dagger)=\LL(C)^\dagger$. Therefore Lemma~B3 of I holds without change, and so does Lemma~1 of I, because the exchange interaction commutes with $\Nhat$.

The proof of Lemma~2 of I relies on Lemma~E1 of I. This lemma concerns the quantities $\theta_{ij}=\Tr(XE_{ij}YE_{ij}^\dagger)\ge0$ of Eq.~(25) of I, where $X$ and $Y$ are the positive semidefinite block matrices of Lemma~B3 of I, and it states that $\theta_{ij}\to0$ as $\Gamma(\xi)\to0$, uniformly in the graph, as long as $d(i,j)$ remains bounded. In I, Lemma~E1 was proved by induction on $d(i,j)$ by means of Lemmas~E5 and E6 of I. Lemma~E5 of I is based on the term $-UN_kCN_k$ of $\LL$ and is the only place where I requires $U>0$, and Lemma~E6 of I is based on the hopping term. In Eq.~\eqref{eq:L} the coefficient $U-\tfrac14Jz_k$ of $N_kCN_k$ can vanish, for instance at all vertices of a regular graph with $J\Delta=4U$. We therefore base the induction on the last sum in Eq.~\eqref{eq:L}, which represents the transverse part of the exchange interaction. In Lemma~E5 of I and in its proof, the operator $N_k$ is replaced by $E_{ij}$ with $i\sim j$, and the map $\LL+U\mathcal N$ with $\mathcal N(M)=N_kMN_k$ is replaced by $\LL+\Wmap$ with
\begin{equation}
 \Wmap(M)=\frac J2M+\frac J4\bigl(E_{ij}ME_{ij}^\dagger+E_{ij}^\dagger ME_{ij}\bigr) .
 \label{eq:W}
\end{equation}
The map $\Wmap$ is nonnegative, and $\LL+\Wmap$ still satisfies Eq.~\eqref{eq:reflect}. The auxiliary Lemmas~E2--E4 of I carry over, because all terms of Eq.~\eqref{eq:L} are located on single vertices or edges. Lemma~E6 of I is not needed, since
\begin{equation}
 E_{kj}=E_{ki}E_{ij}-E_{ij}E_{ki}\qquad(k\ne j) .
 \label{eq:step}
\end{equation}
In this way Lemma~E1 of I is obtained for $i\ne j$. For $i=j$ only the general bound $\theta_{ii}\le4$ is available.

Since $m^{-2}\sum_{i\in I}\theta_{ii}\le4/m$, Lemma~F1 of I holds with the additional term $2/m$ on the right-hand side of Eq.~(F4) of I. The remaining part of the proof of Lemma~2 of I uses the invariance of $G$ under global spin rotations and under the pseudospin rotations~\cite{Yang1989,YangZhang1990} (Lemma~G1 of I). Both invariances hold for the Hamiltonian~\eqref{eq:H}, because the exchange interaction is a scalar product of spin operators and the spin operators commute with the generators of the pseudospin rotations.  Consequently, Lemma~2 of I holds for sufficiently long segments. With $b=(a/8)^4/128$ and $m_0=\lceil8/b\rceil$, Eq.~\eqref{eq:spinlemma} holds for all $m\ge m_0$ under the conditions stated above, with $V_m=m$.

With these modifications the proof of Theorem~1 in I applies. Since Lemma~2 of I is available only for $m\ge m_0$, the infimum in Eq.~(18) of I is taken over $m\ge m_0$, and the two segment lengths $k$ and $m=nk$ are chosen with $k\ge m_0$. This completes the proof of Theorem~\ref{thm:main}.

The complete proof, i.e., the definition of the model and the proof of Theorem~\ref{thm:main}, has been formalized in Lean~4 and is available at \cite{ZenodoTJU}. 

\textit{Discussion.}---On the square lattice Theorem~\ref{thm:main} applies for all $U\ge J$. The values of $U$ quoted in the following refer to $J=t/3$. In the Gutzwiller approximation without antiferromagnetic order~\cite{Zhang2003,Gan2005}, the half-filled system is a $d$-wave gossamer superconductor for $U<U_c$ and a Mott insulator for $U>U_c$, with $U_c=10.23\,t$~\cite{Gan2005}. The same value was obtained in the isotropic limit of the model of Ref.~\cite{Feng2024}. Ref.~\cite{Powell2005} applied the same approximation to the anisotropic triangular lattice. In the square-lattice limit they obtained $U_c\simeq10.3\,t$. In renormalized mean-field calculations that allow for antiferromagnetic order, Ref.~\cite{Yuan2005} found a superconducting state without antiferromagnetic order for $U<5.3\,t$ and a state with coexisting superconducting and antiferromagnetic order for $5.3\,t<U<7\,t$. A superconducting state without antiferromagnetic order was also obtained by Ref.~\cite{Liu2012} at $U=5\,t$ and by Ref.~\cite{Abram2013} for $U<10.6\,t$.

Theorem~\ref{thm:main} excludes superconducting ODLRO in the exact ground state in all these cases, with the exception of the range $U<t/3$, in which it does not apply. In Refs.~\cite{Gan2005,Yuan2005,Liu2012} the order parameter is $\Delta_{\rm sc}=\pm\langle c_{i\dn}c_{j\up}-c_{i\up}c_{j\dn}\rangle$ for neighboring sites $i$ and $j$, with the upper sign on horizontal and the lower sign on vertical bonds. In such a state on a torus with $V$ sites, $\langle\mathcal P_d\rangle=2V\Delta_{\rm sc}$, and hence $V^{-2}\langle\mathcal P_d^\dagger\mathcal P_d\rangle\ge4|\Delta_{\rm sc}|^2$. By Eq.~\eqref{eq:bond}, the same quantity tends to zero as $V\to\infty$ in every exact ground state at half filling, for all $U\ge t/3$. The exact ground state therefore has neither the long-range pair correlations of the gossamer superconductor obtained for $U<U_c$ nor those of the superconducting states obtained when antiferromagnetic order is allowed.

For $5.3\,t<U<7\,t$, where superconductivity was found to coexist with antiferromagnetism~\cite{Yuan2005}, the theorem excludes the superconducting component of the predicted state, whereas the question of antiferromagnetic order remains open. The theorem also does not decide whether the half-filled ground state is metallic or insulating.

Our result does not contradict the cited calculations as variational results. Within a restricted class of trial states, a state with pair order may have the lowest energy. Theorem~\ref{thm:main} shows that this pair order is not a property of the exact ground state. The absence of superconductivity at half filling agrees with the results obtained for $J=4t^2/U$~\cite{Heiselberg2009}, for which the condition $U\ge J$ reads $U\ge2t$, and with a renormalization-group study, in which antiferromagnetism is the main instability close to half filling~\cite{Arrachea2005}.

Since Theorem~\ref{thm:main} holds for arbitrary connected bipartite graphs of bounded degree and for arbitrary pair orbitals, the same conclusion applies to other bipartite lattices, for example to ladders~\cite{Daul2000} and to the honeycomb and cubic lattices, and to pairing of any symmetry. 
The exchange interaction in the form $J(\bm S_i\cdot\bm S_j-\tfrac14n_in_j)$ is not covered, because the density interaction is not invariant under the pseudospin rotations.  The superconducting phases of the doped model~\cite{Spalek2017}, the models with hopping between next-nearest neighbors~\cite{Abram2014,Liu2012}, including the anisotropic triangular lattice~\cite{Powell2005,Powell2007}, and the gossamer superconductivity proposed for twisted bilayer WSe$_2$, which is described by a model on the triangular lattice~\cite{Jin2026}, are therefore outside the scope of our result. Finally, Theorem~\ref{thm:main} is stated for equal hopping amplitudes on all edges and thus does not cover the anisotropic model of Ref.~\cite{Feng2024}, although we expect, as in I, that the proof carries over to bounded real hopping amplitudes. 

\textit{Acknowledgments.}---This work was supported by the Klaus-Tschira Stiftung under Grant No.~00.025.2025.

\textit{AI disclosure.}---The author acknowledges the use of AI tools to assist with research and development of the results presented here. Through iterative exchanges the author and ChatGPT 6.3 Astra by OpenAI transferred the key steps of I to the present model. The author directed the research, checked every step of the proofs and every scientific claim, and takes full responsibility for this work.

\textit{Data availability.}---The Lean source code of the formal proof is openly available~\cite{ZenodoTJU}.

\bibliography{apssamp}

@misc{FausewehI,
  author        = {Fauseweh, Benedikt},
  title         = {Absence of superconductivity in the half-filled {H}ubbard model},
  year          = {2026},
  eprint        = {2612.34872},
  archivePrefix = {arXiv},
  primaryClass  = {cond-mat.str-el}
}

@misc{ZenodoTJU,
  author       = {Fauseweh, Benedikt},
  title        = {Lean 4 formalization of ``{A}bsence of superconductivity in the half-filled $t$-${J}$-${U}$ model''},
  year         = {2026},
  howpublished = {Zenodo},
  note         = {\href{https://doi.org/10.5281/zenodo.25784538}{doi:10.5281/zenodo.25784538}}
}

@inproceedings{Lean4,
  author    = {de Moura, Leonardo and Ullrich, Sebastian},
  title     = {The {L}ean 4 Theorem Prover and Programming Language},
  booktitle = {Automated Deduction -- CADE 28},
  series    = {Lecture Notes in Computer Science},
  volume    = {12699},
  publisher = {Springer},
  address   = {Cham},
  year      = {2021},
  pages     = {625},
  doi       = {10.1007/978-3-030-79876-5_37}
}

@inproceedings{Mathlib,
  author    = {{The mathlib Community}},
  title     = {The {L}ean mathematical library},
  booktitle = {Proceedings of the 9th ACM SIGPLAN International Conference on Certified Programs and Proofs (CPP 2020)},
  publisher = {ACM},
  address   = {New York},
  year      = {2020},
  pages     = {367},
  doi       = {10.1145/3372885.3373824}
}

@article{Hubbard1963,
  author  = {Hubbard, J.},
  title   = {Electron correlations in narrow energy bands},
  journal = {Proc. R. Soc. London, Ser. A},
  volume  = {276},
  pages   = {238},
  year    = {1963},
  doi     = {10.1098/rspa.1963.0204}
}

@article{ZhangRice1988,
  author  = {Zhang, F. C. and Rice, T. M.},
  title   = {Effective {H}amiltonian for the superconducting {C}u oxides},
  journal = {Phys. Rev. B},
  volume  = {37},
  pages   = {3759},
  year    = {1988},
  doi     = {10.1103/PhysRevB.37.3759}
}

@article{Daul2000,
  author  = {Daul, S. and Scalapino, D. J. and White, Steven R.},
  title   = {Pairing Correlations on $t$-${U}$-${J}$ Ladders},
  journal = {Phys. Rev. Lett.},
  volume  = {84},
  pages   = {4188},
  year    = {2000},
  doi     = {10.1103/PhysRevLett.84.4188}
}

@article{Basu2001,
  author  = {Basu, Saurabh and Gooding, R. J. and Leung, P. W.},
  title   = {Enhanced bound-state formation in two dimensions via stripelike hopping anisotropies},
  journal = {Phys. Rev. B},
  volume  = {63},
  pages   = {100506},
  year    = {2001},
  doi     = {10.1103/PhysRevB.63.100506}
}

@article{Spalek2017,
  author  = {Spa{\l}ek, J{\'o}zef and Zegrodnik, Micha{\l} and Kaczmarczyk, Jan},
  title   = {Universal properties of high-temperature superconductors from real-space pairing: $t$-${J}$-${U}$ model and its quantitative comparison with experiment},
  journal = {Phys. Rev. B},
  volume  = {95},
  pages   = {024506},
  year    = {2017},
  doi     = {10.1103/PhysRevB.95.024506}
}

@article{Spalek2022,
  author  = {Spa{\l}ek, J{\'o}zef and Fidrysiak, Maciej and Zegrodnik, Micha{\l} and Biborski, Andrzej},
  title   = {Superconductivity in high-{$T_c$} and related strongly correlated systems from variational perspective: Beyond mean field theory},
  journal = {Phys. Rep.},
  volume  = {959},
  pages   = {1},
  year    = {2022},
  doi     = {10.1016/j.physrep.2022.02.003}
}

@article{Fidrysiak2023,
  author  = {Fidrysiak, Maciej and Rzeszotarski, Bart{\l}omiej and Spa{\l}ek, J{\'o}zef},
  title   = {Tuning topological superconductivity within the {$t$-$J$-$U$} model of twisted bilayer cuprates},
  journal = {Phys. Rev. B},
  volume  = {108},
  pages   = {224509},
  year    = {2023},
  doi     = {10.1103/PhysRevB.108.224509}
}

@article{Xia2025,
  author  = {Xia, Yiyu and Han, Zhongdong and Watanabe, Kenji and Taniguchi, Takashi and Shan, Jie and Mak, Kin Fai},
  title   = {Superconductivity in twisted bilayer {WSe$_2$}},
  journal = {Nature},
  volume  = {637},
  pages   = {833},
  year    = {2025},
  doi     = {10.1038/s41586-024-08116-2}
}

@article{Xia2026,
  author  = {Xia, Yiyu and Han, Zhongdong and Zhu, Jiacheng and Zhang, Yichi and Kn{\"u}ppel, Patrick and Watanabe, Kenji and Taniguchi, Takashi and Mak, Kin Fai and Shan, Jie},
  title   = {Bandwidth-tuned {M}ott transition and superconductivity in moir{\'e} {WSe$_2$}},
  journal = {Nature},
  volume  = {650},
  pages   = {585},
  year    = {2026},
  doi     = {10.1038/s41586-025-10049-3}
}

@article{Zegrodnik2026,
  author  = {Zegrodnik, Micha{\l} and Akbar, Waseem and Biborski, Andrzej and Rademaker, Louk},
  title   = {Optimal superconductivity in twisted bilayer {WSe$_2$} where the {Van Hove} singularity crosses half-filling},
  journal = {Phys. Rev. Research},
  volume  = {8},
  pages   = {L012070},
  year    = {2026},
  doi     = {10.1103/pkf3-fkv4}
}

@article{Laughlin2006,
  author  = {Laughlin, R. B.},
  title   = {Gossamer superconductivity},
  journal = {Philos. Mag.},
  volume  = {86},
  pages   = {1165},
  year    = {2006},
  doi     = {10.1080/14786430500395678}
}

@article{Zhang2003,
  author  = {Zhang, F. C.},
  title   = {Gossamer Superconductor, {M}ott Insulator, and Resonating Valence Bond State in Correlated Electron Systems},
  journal = {Phys. Rev. Lett.},
  volume  = {90},
  pages   = {207002},
  year    = {2003},
  doi     = {10.1103/PhysRevLett.90.207002},
  eprint  = {cond-mat/0209272},
  archivePrefix = {arXiv}
}

@article{Gan2005,
  author  = {Gan, J. Y. and Zhang, F. C. and Su, Z. B.},
  title   = {Theory of {G}ossamer and resonating valence bond superconductivity},
  journal = {Phys. Rev. B},
  volume  = {71},
  pages   = {014508},
  year    = {2005},
  doi     = {10.1103/PhysRevB.71.014508}
}

@article{Powell2005,
  author  = {Powell, B. J. and McKenzie, Ross H.},
  title   = {Half-Filled Layered Organic Superconductors and the Resonating-Valence-Bond Theory of the {Hubbard-Heisenberg} Model},
  journal = {Phys. Rev. Lett.},
  volume  = {94},
  pages   = {047004},
  year    = {2005},
  doi     = {10.1103/PhysRevLett.94.047004}
}

@article{Yuan2005,
  author  = {Yuan, Feng and Yuan, Qingshan and Ting, C. S.},
  title   = {Gossamer superconductivity and antiferromagnetism in the $t$-${J}$-${U}$ model},
  journal = {Phys. Rev. B},
  volume  = {71},
  pages   = {104505},
  year    = {2005},
  doi     = {10.1103/PhysRevB.71.104505}
}

@article{Powell2007,
  author  = {Powell, B. J. and McKenzie, Ross H.},
  title   = {Symmetry of the Superconducting Order Parameter in Frustrated Systems Determined by the Spatial Anisotropy of Spin Correlations},
  journal = {Phys. Rev. Lett.},
  volume  = {98},
  pages   = {027005},
  year    = {2007},
  doi     = {10.1103/PhysRevLett.98.027005}
}

@article{Heiselberg2009,
  author  = {Heiselberg, H.},
  title   = {Hubbard-model calculations of phase separation in optical lattices},
  journal = {Phys. Rev. A},
  volume  = {79},
  pages   = {063611},
  year    = {2009},
  doi     = {10.1103/PhysRevA.79.063611}
}

@article{Liu2012,
  author  = {Liu, Fen-Fen and Zhang, Yong and Yuan, Feng and Xia, Lin-Hua},
  title   = {Effects of the Next Nearest Neighbor Hopping on Superconductivity and Antiferromagnetism of Gossamer Superconductivity},
  journal = {Commun. Theor. Phys.},
  volume  = {57},
  pages   = {727},
  year    = {2012},
  doi     = {10.1088/0253-6102/57/4/29}
}

@article{Abram2013,
  author  = {Abram, M. and Kaczmarczyk, J. and J{\k{e}}drak, J. and Spa{\l}ek, J.},
  title   = {$d$-wave superconductivity and its coexistence with antiferromagnetism in the $t$--${J}$--${U}$ model: Statistically consistent {G}utzwiller approach},
  journal = {Phys. Rev. B},
  volume  = {88},
  pages   = {094502},
  year    = {2013},
  doi     = {10.1103/PhysRevB.88.094502}
}

@article{Abram2014,
  author  = {Abram, M.},
  title   = {$t$-$t'$-${J}$-${U}$ Model in Mean-Field Approximation: Coexistence of Superconductivity and Antiferromagnetism},
  journal = {Acta Phys. Pol. A},
  volume  = {126},
  eid     = {A-25},
  year    = {2014},
  doi     = {10.12693/APhysPolA.126.A-25}
}

@article{Feng2024,
  author  = {Feng, Yifan and Lou, Jie and Chen, Yan},
  title   = {Superconducting and charge-ordered states in the anisotropic $t$--${J}$--${U}$ model},
  journal = {Sci. Rep.},
  volume  = {14},
  pages   = {1416},
  year    = {2024},
  doi     = {10.1038/s41598-024-51829-7}
}

@article{Arrachea2005,
  author  = {Arrachea, Liliana and Zanchi, Dra{\v{z}}en},
  title   = {${U}$-${J}$ synergy effect for high-${T}_c$ superconductors},
  journal = {Phys. Rev. B},
  volume  = {71},
  pages   = {064519},
  year    = {2005},
  doi     = {10.1103/PhysRevB.71.064519}
}

@article{Jin2026,
  author  = {Jin, Hui-Ke and Ji, Guangyue and Wang, Zhan and Wang, Jie and Zhang, Fu-Chun},
  title   = {Gossamer Superconductivity in Moir{\'e} {WSe$_2$} Bilayer},
  journal = {Phys. Rev. Lett.},
  volume  = {137},
  pages   = {196504},
  year    = {2026},
  doi     = {10.1103/mvnb-m6fd}
}

@article{Yang1962,
  author  = {Yang, C. N.},
  title   = {Concept of Off-Diagonal Long-Range Order and the Quantum Phases of Liquid {He} and of Superconductors},
  journal = {Rev. Mod. Phys.},
  volume  = {34},
  pages   = {694},
  year    = {1962},
  doi     = {10.1103/RevModPhys.34.694}
}

@article{Tasaki2021,
  author  = {Tasaki, Hal and Watanabe, Haruki},
  title   = {Off-diagonal long-range order implies vanishing charge gap},
  journal = {Phys. Rev. B},
  volume  = {104},
  pages   = {L180501},
  year    = {2021},
  doi     = {10.1103/PhysRevB.104.L180501}
}

@article{Lieb1989,
  author  = {Lieb, Elliott H.},
  title   = {Two theorems on the {H}ubbard model},
  journal = {Phys. Rev. Lett.},
  volume  = {62},
  pages   = {1201},
  year    = {1989},
  doi     = {10.1103/PhysRevLett.62.1201},
  note    = {\href{https://doi.org/10.1103/PhysRevLett.62.1927.5}{\textbf{62}, 1927(E) (1989)}}
}

@article{Yang1989,
  author  = {Yang, Chen Ning},
  title   = {$\eta$ pairing and off-diagonal long-range order in a {H}ubbard model},
  journal = {Phys. Rev. Lett.},
  volume  = {63},
  pages   = {2144},
  year    = {1989},
  doi     = {10.1103/PhysRevLett.63.2144}
}

@article{YangZhang1990,
  author  = {Yang, Chen Ning and Zhang, S. C.},
  title   = {{SO}$_4$ symmetry in a {H}ubbard model},
  journal = {Mod. Phys. Lett. B},
  volume  = {4},
  pages   = {759},
  year    = {1990},
  doi     = {10.1142/S0217984990000933}
}

\end{document}